\documentclass[%
 reprint,
superscriptaddress,
 amsmath,amssymb,
 aps,
]{revtex4-2}

\usepackage[english]{babel}

\usepackage{amsmath}
\usepackage{graphicx}
\usepackage[colorlinks=true, allcolors=blue]{hyperref}
\usepackage{multirow}
\usepackage{mathrsfs}
\usepackage{upgreek}
\usepackage{siunitx}
\usepackage{lineno}
\usepackage{float}
\usepackage{gensymb}
\usepackage{textcomp}

\begin{document}

\title{Nanoaerogels with extreme thermomechanical properties \\ 
for miniaturized thermal packaging}

\author{Eldho Abraham}
\affiliation{Department of Physics, University of Colorado, Boulder, Colorado, 80302}
\affiliation{Renewable and Sustainable Energy Institute, National Renewable Energy Laboratory and University of Colorado, Boulder, CO 80309, USA}
\author{Prajit Rawte}
\affiliation{Ann and HJ Smead Department of Aerospace Engineering Sciences, University of Colorado, Boulder, Colorado, 80303}
\author{Jan Bart ten Hove}
\affiliation{Department of Physics, University of Colorado, Boulder, Colorado, 80302}
\author{Adam J. Ollanik}
\affiliation{Physical Measurement Laboratory National Institute of Standards and Technology (NIST), Boulder, Colorado, 80302}
\affiliation{Department of Physics, University of Colorado, Boulder, Colorado, 80302}
\author{Taewoo Lee}
\affiliation{Department of Physics, University of Colorado, Boulder, Colorado, 80302}
\author{Hayden E. Fowler }
\affiliation{Department of Chemical and Biological Engineering, University of Colorado, Boulder, Colorado, 80302}
\author{Timothy J. White}
\affiliation{Department of Chemical and Biological Engineering, University of Colorado, Boulder, Colorado, 80302}
\author{Kris A Bertness}
\affiliation{Physical Measurement Laboratory National Institute of Standards and Technology (NIST), Boulder, Colorado, 80302}
\author{Mahmoud I. Hussein}
\email{mih@colorado.edu}
\affiliation{Ann and HJ Smead Department of Aerospace Engineering Sciences, University of Colorado, Boulder, Colorado, 80303}
\affiliation{Department of Physics, University of Colorado, Boulder, Colorado, 80302}
\author{Ivan I. Smalyukh}
\email{ivan.smalyukh@colorado.edu}
\affiliation{Department of Physics, University of Colorado, Boulder, Colorado, 80302}
\affiliation{International Institute for Sustainability with Knotted Chiral Meta Matter (WPI-SKCM$^2$), Hiroshima University, 1-3-1 Kagamiyama, Higashi-Hiroshima, Hiroshima 739-8531, Japan}
\affiliation{Materials Science and Engineering Program and Department of Electrical, Computer, and Energy Engineering, University of Colorado, Boulder, CO 80309, USA}
\affiliation{Renewable and Sustainable Energy Institute, National Renewable Energy Laboratory and University of Colorado, Boulder, CO 80309, USA}
\email{ivan.smalyukh@colorado.edu}

\begin{abstract}
Miniaturized thermal packaging demands insulation that combines ultralow thermal conductivity with chemical and mechanical robustness across length scales, from nanoconfined voids to millimeter-scale packaging layers. Here we report surfactant-templated, silsesquioxane-derived \textit{nanoaerogels} with a pore-size distribution concentrated in the few-to-tens-of-nanometers size regime, enabling conformal integration within architected structures while preserving aerogel-class superinsulation. The nanoaerogels exhibit an exceptionally low room-temperature thermal conductivity of \(\sim 10\)~mW\,m$^{-1}$\,K$^{-1}$, decreasing further under vacuum. In device-relevant stacks, the nanoaerogel fills confined spaces spanning nanometers to millimeters, remains chemically non-corrosive, and reduces heat leakage relative to uninsulated assemblies. Despite ultralow density, the nanoaerogels sustain tensile, compressive, and dynamic bending loads at temperatures ranging from 20 to \(400\,^{\circ}\mathrm{C}\), with mechanical properties exhibiting  emergent behavior with varying temperature. Furthermore, a measured near-zero Poisson's ratio and near-zero thermal expansion ensure exceptional dimensional stability during thermal cycling. These results establish our nanoaerogels as a single superinsulation platform that bridges nanoconfined integration and scalable thermal packaging in realistic thermomechanical environments.
\end{abstract}

\maketitle

Thermal management is a critical constraint in the physical realization of modern high-performance systems, from exascale computing and next-generation space platforms to advanced energy-harvesting devices~\cite{Moore2014ThermalMgmt,shalf2010exascale,kim2025review,abraham2023sicella,fleury2020bacterial}. This constraint extends across the full packaging hierarchy, encompassing materials, interfaces, device geometries, modules, and final packages.
Historically, thermal packaging was treated largely as a macroscale problem of heat spreading and rejection. Today, however, the rapid evolution of miniaturized technologies increasingly shifts the bottleneck toward nanoscale heat flow: dense feature arrays and interfaces enable macroscopic performance improvements, but they also shape thermal transport \cite{maldovan2013sound,qian2021phonon,spann2023semiconductor,Cahill2014NanoscaleTransport} and can amplify thermomechanical reliability constraints under thermal cycling \cite{Bender2024PackagingReliability,dou2025development}. Thermal packaging must therefore evolve beyond passive housing to become a functional multiscale bridge---one that integrates within nanoconfined features while providing the mechanical and thermal robustness required at the macroscale.\\
\indent Aerogels are compelling candidates for thermal packaging because their highly porous networks suppress both solid- and gas-phase heat transport, enabling exceptionally low thermal conductivity \cite{kistler1931coherent,Fricke1997Aerogels,Koebel2012Superinsulation}. Gas conduction becomes Knudsen-effect-limited as pore dimensions become comparable to the gas molecule mean free path \cite{Koebel2012Superinsulation,Liu2022SolidGasKnudsen}. However, bringing aerogel-class superinsulation into functional device architectures remains challenging, particularly at the nanoscale. Most aerogels are mechanically fragile and susceptible to damage during handling and integration \cite{Koebel2012Superinsulation,Fan2001MEMSThinFilmAerogel,Choi2022AerogelInterconnect,liu2018flexible}, and they can undergo shrinkage, collapse, or densification during drying and subsequent thermal exposure \cite{stojanovic2019ambient,Zemke2022Springback}. Porous networks in general are also vulnerable to standard microfabrication steps, including plasma processing and chemical--mechanical polishing. These processes can densify, contaminate, or mechanically degrade ultralow-density porous materials \cite{Baklanov2013PlasmaLowK,Choi2022AerogelInterconnect}. Most critically, the broad, hierarchical pore structure of many conventional aerogels limits their incorporation into nanoscale device features, particularly where uniform, large-void-free filling is required.\\
\indent In recent years, advances in organic–inorganic hybrid chemistries have enabled aerogels with improved mechanical resilience and recoverability. In particular, methylsilsesquioxane/poly(methylsilsesquioxane) (MSQ/PMSQ)-type networks derived from methyltrimethoxysilane (MTMS) can exhibit pronounced compliance and ``spring-back'' behaviour while retaining low thermal conductivity \cite{kanamori2007new,kanamori2009sol,kanamori2011transition,hayase2014thermal,Hayase2016SpringBack,Ueoka2024FlexiblePMSQ}. In parallel, aerogel and aerogel-like porous thin films have been deposited on substrates and characterized using thin-film thermal metrology, demonstrating device-relevant geometries and quantifying heat transport in integrated film form factors \cite{Fan2001MEMSThinFilmAerogel,SilicaAerogelFilms2004,Bauer2011ThreeOmega,Hopkins2012MinimumK}. Despite these developments, a single insulation platform that simultaneously offers aerogel-class superinsulation, chemical and mechanical robustness, and the ability to bridge nanostructure infill to macroscale packaging has yet to be realized.\\
\begin{figure*}[ht]
\centering
\includegraphics{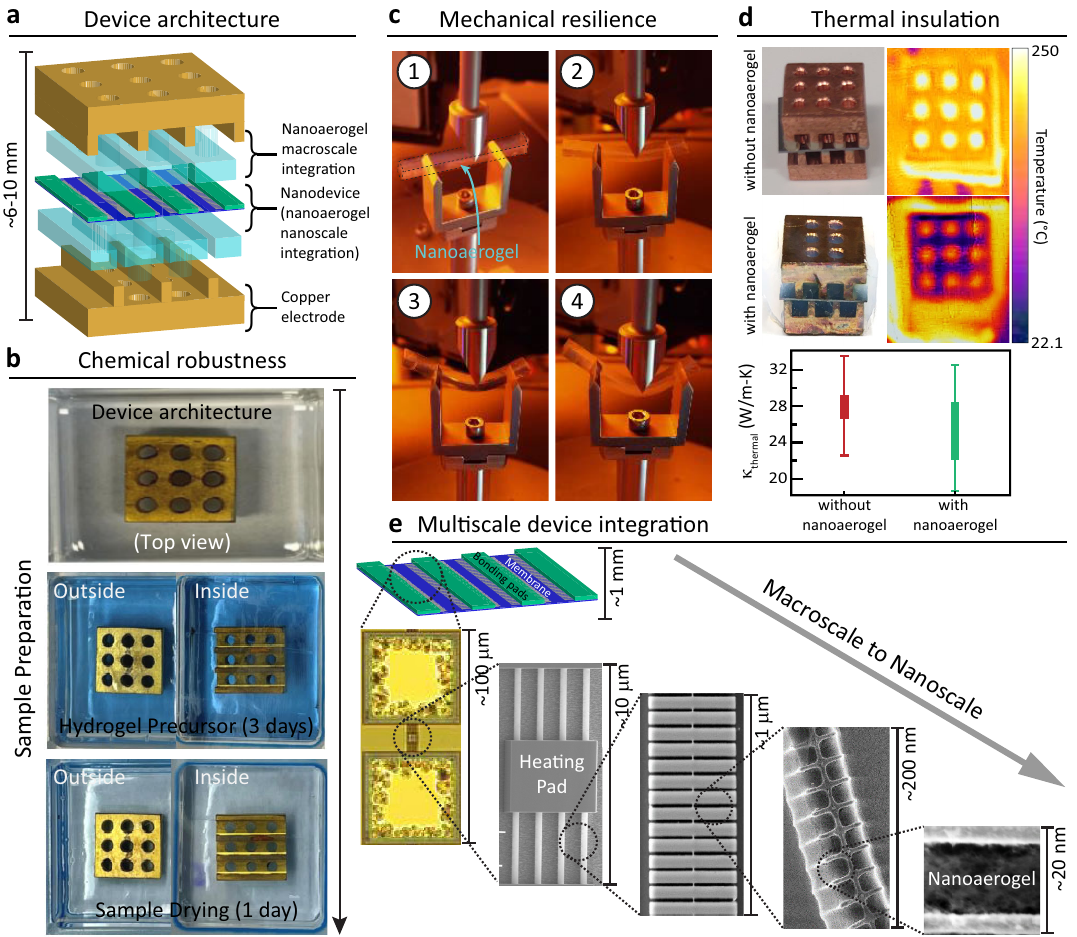}
\caption{\textbf{Multiscale integration of superinsulating mesoporous nanoaerogels into architected devices. a,} Schematic of the device architecture, illustrating macroscopic nanoaerogel packaging and nanoscale integration within the architected region between metallic electrodes. \textbf{b,} Chemical compatibility of the copper electrode frame during the encapsulation workflow; components show no observable degradation after exposure to precursor solutions and supercritical drying. \textbf{c,} Three-point bending demonstration of mechanical robustness of the nanoaerogel with porosity $\Phi$-93. \textbf{d,} Infrared thermography comparing temperature fields for devices in contact with a metal plate held at 250$\,^{\circ}\mathrm{C}$  with and without nanoaerogel integration, illustrating significantly reduced heat leakage and effective thermal conductivity. \textbf{e,} Hierarchical imaging confirming nanoaerogel infiltration into the nanoscale features of the architected region. Electron microscopy shows successful filling of gaps as small as $\sim20$ nm.}
\label{fig:Fig_01}
\end{figure*} 
\indent Resilience at elevated temperatures adds a critical dimension to these already demanding challenges. Inorganic aerogels, including ceramic and ceramic-derived frameworks, can tolerate very high temperatures, yet radiative heat transfer and thermomechanical instability can degrade effective insulation performance \cite{Guo2022HypocrystallineCeramicAerogels,xu2019double,su2020anisotropic}. Some aerogels, like polyimide-based systems, offer processability and toughness; however, sustaining aerogel-class superinsulation together with mechanical integrity across device-relevant temperature windows remains nontrivial and chemistry- and process-dependent \cite{PolyimideAerogelReview2025}.

\begin{figure*}[htbp]
    \centering
    \includegraphics{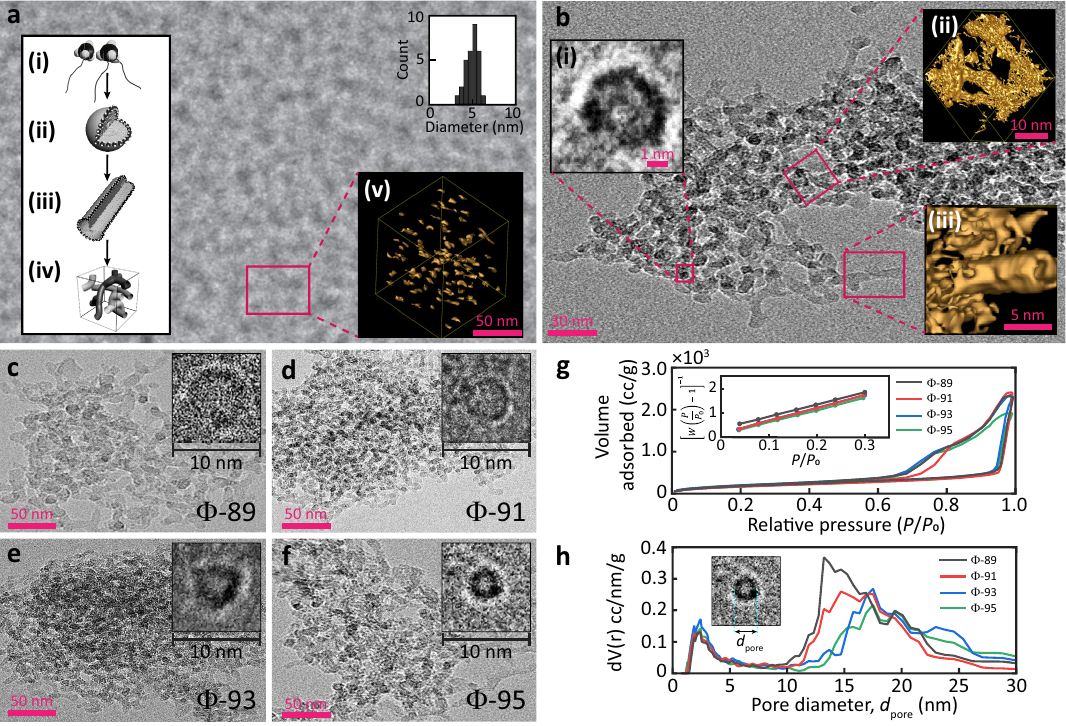}
    \caption{\textbf{Micelle-mediated assembly and hierarchical tubular mesoporosity of silsesquioxane-derived nanoaerogels.}
    \textbf{a,} Cryo-TEM micrograph of the precursor solution showing nanoscale templating entities; inset histogram shows the characteristic micelle size distribution. Insets (\textbf{i--iv}) schematically illustrate the micelle formation and the subsequent structural evolution of hollow tubular architectures, and (\textbf{v}) the 3D rendering of a cryo-electron tomographic reconstruction of the templating micelle units within the precursor matrix.
    \textbf{b,} High-resolution TEM image of the dried nanoaerogel revealing an interconnected tubular network. Insets: \textbf{i,} representative tubular pore cross-section at the few-nanometer scale; \textbf{ii,} tomographic reconstruction of the 3D network; and \textbf{iii,} surface rendering highlighting the hollow-tubular morphology.
    \textbf{c--f,} Representative TEM images of nanoaerogels with porosities of $\Phi$-89 (\textbf{c}), $\Phi$-91 (\textbf{d}), $\Phi$-93 (\textbf{e}), and $\Phi$-95 (\textbf{f}), demonstrating preservation of the tubular motif across compositions.
    \textbf{g,} Nitrogen adsorption–desorption isotherms (inset: Brunauer–Emmett–Teller (BET) analysis) exhibiting a significant hysteresis consistent with mesoporosity.
    \textbf{h,} Pore size distributions as a function of diameter for representative samples, showing systematic pore volume shifts with increasing porosity.}
    \label{fig:Fig_02}
\end{figure*}

\indent These requirements become especially stringent when nanoscale thermal technologies are scaled toward practical device packaging. Real-world implementation requires materials that can bridge nanofabricated functional components and millimeter-scale assemblies while preserving isolated thermal pathways and protecting delicate nanostructures from mechanical damage. Here we introduce silsesquioxane-derived \textit{nanoaerogels} designed for miniaturized thermal packaging, where insulation must function within nanoconfined features while retaining package-scale utility. We use the term \textit{nanoaerogel} to denote an aerogel platform with a nano- and mesoporous skeleton, with pore sizes concentrated in the 2--50~nm range (Fig.~\ref{fig:Fig_02}a--h), that can conformally occupy nanoscale voids---down to \(\lesssim 20\)~nm gaps---while also being processed as millimeter-scale insulating layers for macroscopic thermal packaging (Fig.~\ref{fig:Fig_01}a,e). To demonstrate device-level integration, the nanoaerogels were encapsulated within an ultrathin suspended silicon membrane containing an ordered nanowall array, a nanostructured architecture known as a nanophononic metamaterial (NPM), with the corresponding device architecture and fabrication workflow shown in Extended Data Figs.~1--3. The integration route produced no observable chemical degradation of the copper-framed nanodevice components (Fig.~\ref{fig:Fig_01}b, Extended Data Fig.~2), and the resulting structures preserve low thermal conductivity and mechanical integrity under substantial loading and elevated temperatures (Fig.~\ref{fig:Fig_01}c,d). Together, these results establish a mechanically robust, thermally stable superinsulating platform for miniaturized and scalable packaging across nano- to macroscale dimensions.

\textbf{Synthesis and nanocharacterization.} The nanoaerogels are synthesized via a surfactant-templated sol--gel route engineered to preserve nanoscale porosity while enabling casting into device-relevant form factors (Extended Data Table~1) \cite{bhardwaj2025mesoporous}. The micelle-mediated templating (Fig.~\ref{fig:Fig_02}a(i--iv)) yields a hierarchical tubular mesoporous architecture. Self-assembled surfactant aggregates act as structure-directing units during sol--gel condensation and define the characteristic pore length and size scales of this hollow tubular fashion retained after drying, which can be tuned through the final porosity of the nanoaerogel. Owing to their amphiphilic character in the precursor solution, these surfactants function as porogens that regulate particle growth and microstructural evolution (Fig.~\ref{fig:Fig_02}a; Supplementary Video~1).

\begin{figure*}[htbp]
\centering
\includegraphics{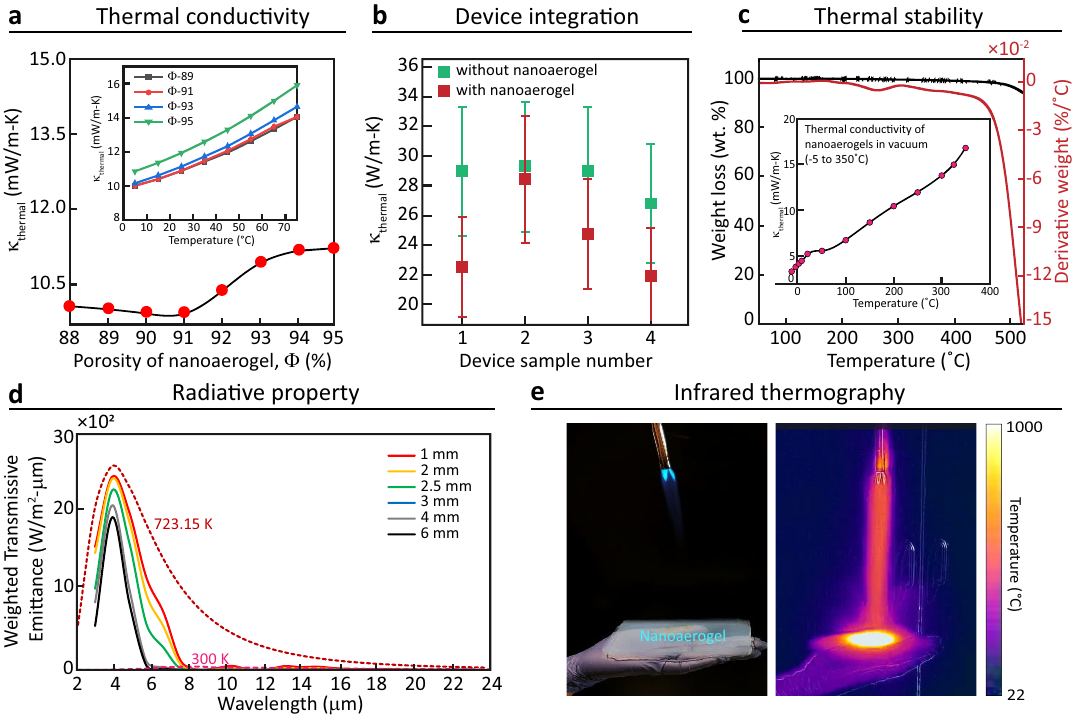}
\caption{\textbf{Thermal transport, integration performance, and extreme-environment stability.}
\textbf{a,} Averaged thermal conductivity ($\kappa_{\text{thermal}}$) as a function of nanoaerogel porosity; a minimum in $\kappa_{\text{thermal}}$ is observed at $\Phi \approx 91\%$. Inset: Temperature-dependent $\kappa_{\text{thermal}}$ from $5$ to $75\,^{\circ}\mathrm{C}$ across multiple porosities.
\textbf{b,} Effective thermal conductivity of architected assemblies with and without nanoaerogel integration, illustrating no significant change in heat transport upon material incorporation.
\textbf{c,} Thermogravimetric analysis (TGA) and derivative thermogravimetry (DTG) defining the material’s thermal stability limits. Inset: $\kappa$ measured under vacuum from $-5$ to $350\,^{\circ}\mathrm{C}$, demonstrating the retention of superinsulation at elevated temperatures.
\textbf{d,} Blackbody-weighted infrared transmissive emittance spectra for varying nanoaerogel thicknesses (1--6\,mm), showing the use of optical thickness to modulate radiative leakage.
\textbf{e,} Localized thermal shielding demonstration: a 6-mm-thick nanoaerogel block ($\Phi- 91$) protects a human hand from a direct propane torch flame ($T_{\mathrm{flame}} > 1000\,^{\circ}\mathrm{C}$). Corresponding infrared thermography reveals a steep temperature gradient and stable shielding under extreme hot-spot conditions.}
\label{fig:Fig_03}
\end{figure*}

Cryogenic transmission electron microscopy (cryo-TEM) of the early-stage precursor solution reveals the emergence of templating entities with a narrow size distribution (Fig.~\ref{fig:Fig_02}a inset, histogram), while tomographic rendering resolves their three-dimensional organization within the precursor matrix (Fig.~\ref{fig:Fig_02}a(v)). Following gelation, solvent exchange and supercritical drying retain this templated architecture in the final nanoaerogel.

High-resolution TEM of the dried nanoaerogel confirms that the framework is dominated by an interconnected hollow-tubular motif, differing from the particulate networks characteristic of traditional aerogels  (Fig.~\ref{fig:Fig_02}b; Supplementary Video~2). Local magnification resolves pore cross-sections at the few-nanometers scale  (Fig.~\ref{fig:Fig_02}b(i)), and three-dimensional electron-tomography reconstructions reveal that these tubular elements form a continuous, percolating network with open internal voids  (Fig.~\ref{fig:Fig_02}b(ii,iii)). Crucially, this morphology is geometrically preserved across the four investigated porosities—$89\%$ ($\Phi-89$), $91\%$ ($\Phi-91$), $93\%$ ($\Phi-93$), and $95\%$ ($\Phi-95$)  (Fig.~\ref{fig:Fig_02}c–f)—indicating that porosity tuning modulates the solid fraction and network spacing without altering the underlying structural class (Extended Data Fig. 4).

Gas adsorption measurements further corroborate this microscopy-derived structural model. Adsorption–desorption isotherms exhibit significant hysteresis (Fig.~\ref{fig:Fig_02}g), characteristic of mesoporosity, with pore-volume distributions spanning the few- to tens-of-nanometers range (Fig.~\ref{fig:Fig_02}h). The distributions reveal a combination of nanometer-scale internal tubular features and larger inter-tube voids, with pore dimensions ranging from 2\,nm to 30\,nm (Fig.~\ref{fig:Fig_02}h). BET analysis yields a specific surface area of 714\,m$^2$\,g$^{-1}$ for $\Phi-95$ (average pore size 2.0\,nm; particle diameter 3.81\,nm), compared to 474\,m$^2$\,g$^{-1}$ for $\Phi-89$ (average pore size 4.2\,nm; particle diameter 6.9\,nm). This hierarchical organization—nanometer-scale hollow tubes assembled into a 3D mesoporous skeleton—provides the structural foundation for the nanoaerogel's exceptional thermal and mechanical properties.

\textbf{Porosity-tuned ultralow thermal conductivity.} Fig.~\ref{fig:Fig_03} summarizes the thermal performance of the nanoaerogels across the scales and mechanisms relevant to packaging, including intrinsic heat transport, architecture-level integration, and radiative response under high-temperature and hot-spot conditions. The nanoaerogels exhibit aerogel-class superinsulation ($\sim10.5$\,mW\,m$^{-1}$\,K$^{-1}$) across the investigated porosity window (\(\Phi=88\)--95\%) (Fig.~\ref{fig:Fig_03}a), with room-temperature thermal conductivities well below that of still air (\(\sim\)27\,mW\,m$^{-1}$\,K$^{-1}$). The low-\(\kappa_{\mathrm{thermal}}\) state persists from \(5\) to \(75\,^{\circ}\mathrm{C}\) (Fig.~\ref{fig:Fig_03}a, inset), with only a modest temperature dependence consistent with the coupled contributions of residual gas-phase conduction in nanoconfined pores and solid-network transport through the low-volume-fraction polysiloxane skeleton \cite{Fricke1997AerogelsReview,Li2017GasContributed,Koebel2012Superinsulation,Fu2022ThermalModelReview,Liu2022SolidGasKnudsen}.

A minimum thermal conductivity is observed at $\Phi$-91, representing an optimal balance between suppressed solid and gas-phase transport. At this porosity, the sparse tubular network strongly restricts phonon propagation, while the mesoporous architecture confines gas molecules to pores smaller than their molecular mean free path, effectively suppressing gaseous conduction via the Knudsen effect. Furthermore, the architecture inhibits convective transfer. Porosity governs the balance between solid-network and gas-phase heat conduction and therefore provides a key design parameter for tuning insulation performance~\cite{Fricke1997AerogelsReview}.  

\textbf{Architecture-level insulation and integration.}
To bridge intrinsic transport to miniaturized device-scale behavior, we evaluated the effective thermal conductivity of architected assemblies with and without nanoaerogel integration (Fig.~\ref{fig:Fig_03}b). In all cases, nanoaerogel infiltration preserves the original effective thermal conductivity of the baseline architecture. This demonstrates that the material’s insulation functionality is preserved throughout processing, remaining robust to the stresses of nanoconfined infiltration or supercritical drying.

\textbf{Thermal stability and elevated-temperature resilience.}
Thermogravimetric analysis (TGA) of a representative $\Phi$-91 sample delineates a broad operational window, with minimal mass loss up to a high-temperature degradation threshold (Fig.~\ref{fig:Fig_03}c). This resilience is attributed to the high bond strength and conformational flexibility of the Si–O–Si backbone, together with a mesoporous framework capable of accommodating thermally induced strain \cite{GelestHighTPolysiloxanes,Zhang2023MSQAerogels,Guo2019MSQAerogels}. Vacuum measurements within $-5$ to $350\,^{\circ}\mathrm{C}$ confirm the ultralow thermal conductivity across a wide temperature range (Fig.~\ref{fig:Fig_03}c, inset). By suppressing gas conduction, these measurements establish a reliable foundation for high-temperature thermal packaging under non-convective conditions. Additionally, nanoaerogels are intrinsically superhydrophobic, maintaining their mechanical integrity and thermal stability even under hot-water exposure (Supplementary Video 3).

\textbf{Radiative heat transfer and infrared thermography.}
As radiative transfer becomes dominant at elevated temperatures, we quantified the blackbody-weighted transmissive emittance as a function of wavelength and thickness (Fig.~\ref{fig:Fig_03}d). The thickness dependence indicates that sample thickness serves as a practical lever to suppress radiative leakage, complementing the porosity-mediated control of conductive transport. Finally, propane torch exposure and infrared thermography (Fig.~\ref{fig:Fig_03}e) provide a compelling demonstration of thermal shielding: despite intense localized heating, the nanoaerogel sustains a steep temperature gradient, confirming its efficacy as a robust insulation layer under extreme hot-spot conditions (Supplementary Video~4).

\begin{figure*}[t!]
\centering
\includegraphics{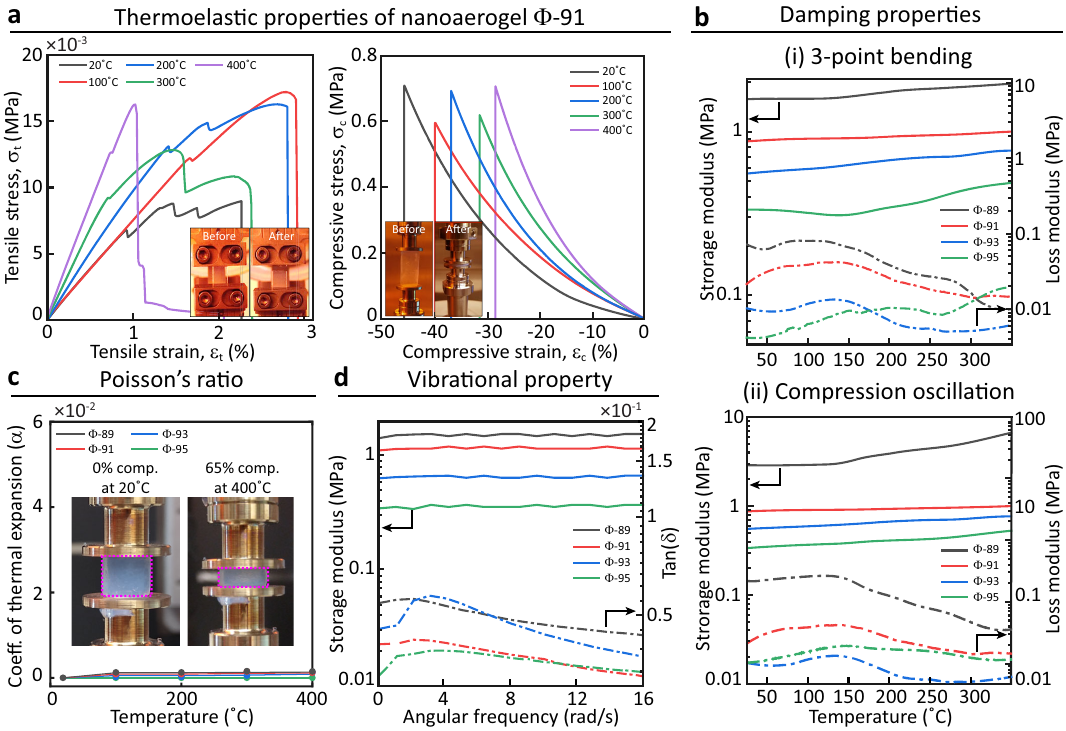}
\caption{\textbf{Thermoelastic response, damping, and thermomechanical invariants.}
\textbf{a,} Uniaxial tensile (left) and compressive (right) stress--strain behavior for a representative nanoaerogel ($\Phi-91$) measured from \(20\) to \(400\,^{\circ}\mathrm{C}\). Insets: optical images of the sample before and after deformation.
\textbf{b,} Temperature-dependent viscoelastic response under oscillatory loading: i, three-point bending and ii, compression oscillation, showing storage modulus (solid lines) and loss modulus (dash–dotted lines) for the porosity series (\(\Phi-89, 91, 93,\) and $ 95$).
\textbf{c,} Apparent Poisson's ratio as a function of temperature for the porosity series in compressive thermoelastic response. Insets: representative images at 0\% and 65\% compression at \(20\,^{\circ}\mathrm{C}\) and \(400\,^{\circ}\mathrm{C}\). \textbf{d,}  Frequency-dependent mechanical response, showing storage modulus and $\tan \delta$ as functions of angular frequency for the porosity series.}
\label{fig:Fig_04}
\end{figure*}

Together, these results show that nanoaerogels combine tunable, ultralow thermal conductivity with nanolevel integration compatibility and radiative characteristics that remain favorable at high temperatures, supporting their use as a unified multiscale thermal packaging medium. Figure~\ref{fig:Fig_04} then quantifies the thermoelastic and viscoelastic behavior of the nanoaerogels, capturing an atypical mechanical evolution: in contrast to the monotonic softening characteristic of most solids, both stiffness and strength exhibit a non-monotonic temperature dependence. 

\textbf{Thermoelastic response and strengthening.} Fig.~\ref{fig:Fig_04} quantifies the thermoelastic and viscoelastic behavior of the nanoaerogels, capturing an atypical mechanical evolution: in contrast to the monotonic softening characteristic of most solids, both stiffness and strength exhibit a non-monotonic temperature dependence. Uniaxial tensile and compressive stress--strain curves for the $\Phi-91$ nanoaerogel demonstrate progressive reinforcement from room temperature to intermediate temperatures (Fig.~\ref{fig:Fig_04}a). Tensile breaking stress increases from $\sim$7~kPa at 20\,$^{\circ}$C to $>16$~kPa following thermal exposure, accompanied by enhanced strain-to-failure at 100 and 200\,$^{\circ}$C. At 400\,$^{\circ}$C, the material remains mechanically intact, although its strain-bearing capability decreases, consistent with high-temperature embrittlement. Under compression, the response follows the characteristic elastic--plateau--densification sequence: (i) a initial linear-elastic regime at small strain (\(\varepsilon_{c} \lesssim 5\%\)), (ii) a plateau associated with progressive pore-wall bending, buckling, and distributed collapse (\(5\%\lesssim\varepsilon_{c}\lesssim 20\%\)), and (iii) densification at larger strains (\(\varepsilon_{c} \gtrsim 20\%\)), where stress rises sharply as void space decreases. With increasing temperature, the compressive modulus rises systematically while the failure strain decreases, reflecting increased network rigidity and reduced extensibility (see Extended Data Fig.\~5 and Supplementary Videos 5,6  for compressive stress–strain data across extended porosities and temperatures).\\
\begin{figure*}[t!]
\centering
\includegraphics{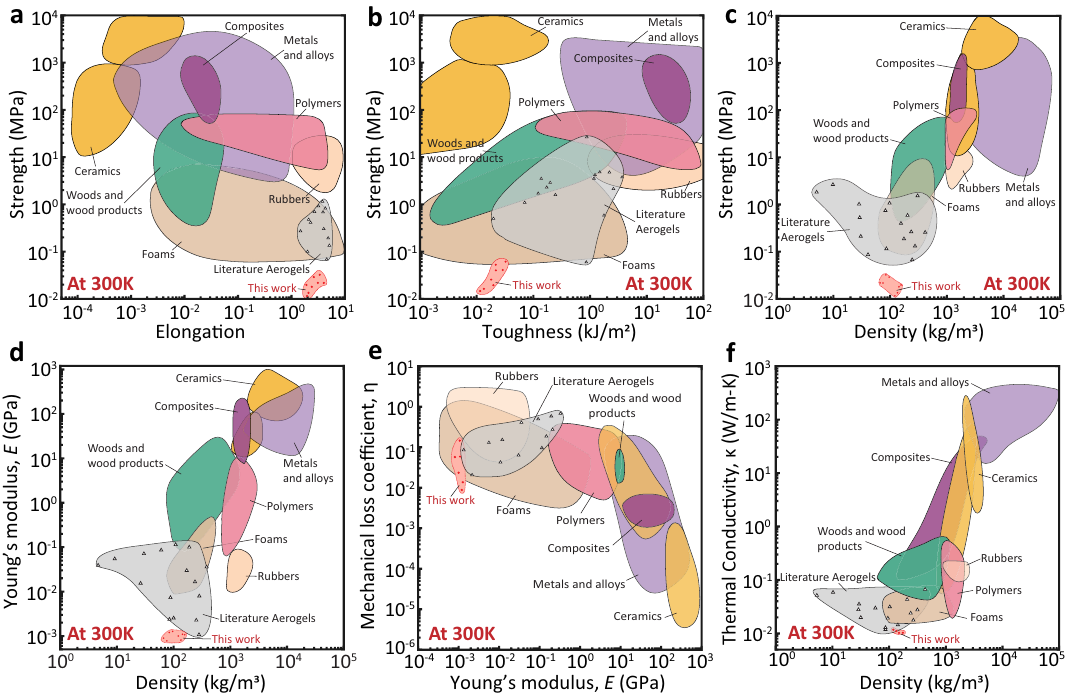}
\caption{\textbf{Multifunctional benchmarking of nanoaerogel performance at 300~K.} 
\textbf{a--d,} Ashby charts comparing the mechanical properties of nanoaerogels with literature-reported aerogels \cite{alaoui2008comparison, pierre2023silica, zhao2020additive, woignier2015mechanical, chang2014preparation, shahroze2021mechanical, sp2021advanced, lee2020recent, lu1992thermal, rege2020microstructural, shin2012mechanical, ye2018machinable, guo2018highly, filimonova2024effect, guo2012tailoring, barlis2024fabrication} and representative material classes \cite{ashby2005materials}: \textbf{a,} strength versus elongation; \textbf{b,} strength versus toughness; \textbf{c,} strength versus density; and \textbf{d,} Young’s modulus versus density. In these property spaces, the nanoaerogels exhibit a balance of compliance and resilience suited for constrained integration. 
\textbf{e,} Mechanical loss coefficient ($\eta$) versus Young’s modulus ($E$), highlighting that the material retains insulation-relevant compliance without entering a highly dissipative regime. 
\textbf{f,} Thermal conductivity ($\kappa$) versus density, showing that the nanoaerogels occupy a regime of lower room-temperature $\kappa$ than most reported aerogels and porous solids at comparable densities. Shaded regions represent established property envelopes for various material classes. Collectively, this multifunctional profile supports the platform's robust deployment in device-integrated thermal packaging.}
\label{fig:Fig_05}
\end{figure*}
\indent \textbf{Origins of thermally activated strengthening.}
The observed strengthening at intermediate temperatures is consistent with the thermally activated maturation of the organosiloxane network, including post-condensation and post-cross-linking that increase siloxane connectivity \cite{briesenick2025thermal}. In MTMS-derived silsesquioxane aerogels, moderate heating can therefore increase the effective crosslink density and inter-junction connectivity within the tubular skeleton, enhancing stiffness and strength while preserving recoverability. At higher temperatures (\(\sim 400\,^{\circ}\)C), methyl-containing siloxane and silsesquioxane networks can undergo oxidative transformation followed by further condensation and densification, stiffening the backbone while reducing molecular extensibility and lowering strain-to-failure. This two-regime behavior is consistent with the thermal-stability envelope established by TGA (Fig.~\ref{fig:Fig_03}c) and explains the expanded operational window of these nanoaerogels at elevated temperatures (Supplementary Video~5).\\
\indent \textbf{Elasticity and dimensional stability.}
Dynamic mechanical analysis (DMA) reveals that the elevated-temperature strengthening persists under oscillatory loading. Under three-point bending oscillation (Fig.~\ref{fig:Fig_04}b(i)), the storage modulus (solid lines), which quantifies elastic energy storage during deformation, increases with temperature for all porosities. By contrast, the loss modulus (dash--dotted lines), which represents viscous energy dissipation, remains comparatively bounded and often decreases above \(\sim 150\,^{\circ}\mathrm{C}\), indicating that dissipation does not diverge at high temperatures. Similar trends occur under compression (Fig.~\ref{fig:Fig_04}b(ii)), where the $\Phi-89$ storage modulus increases from $\sim$2.8~MPa at room temperature to $\sim$9.1~MPa at 350\,$^{\circ}$C, corresponding to a $\sim$225\% enhancement. Across loading modes, higher solid fraction (lower porosity) yields larger absolute moduli, while the temperature provides an additional reinforcement effect consistent with network maturation (see Extended Data Fig.~6 and Supplementary Video~7 for tensile and bending stress–strain data acquired across a wide range of porosities and temperatures) \cite{chang2024multiscale,briesenick2025thermal}. \\
\indent Frequency sweeps reveal modest rate dependence and low $\tan \delta$ (Fig.~\ref{fig:Fig_04}d), supporting mechanical reliability under vibration. This behavior is consistent with viscoelastic relaxation partially constrained by the crosslinked tubular mesostructure: at higher frequencies, molecular rearrangements cannot keep pace with the applied deformation, yielding a more elastic response with higher storage modulus and reduced \(\tan\delta\)) (see Extended Data Fig.~6--7 for additional DMA datasets across extended porosities and loading models). \\
\indent The apparent Poisson’s ratio remains near zero across all temperatures and porosities, implying minimal lateral deformation. Together with a near-zero coefficient of thermal expansion, this response ensures exceptional dimensional stability and minimizes parasitic stresses on neighboring components during thermal cycling (Fig.~\ref{fig:Fig_04}c; Supplementary Video~7). 

\textbf{Benchmarking and broader impact.}
To contextualize these results within the broader landscape of structural and porous solids, we benchmark the silsesquioxane-derived nanoaerogels using Ashby-style property maps at $300\,\text{K}$ (Fig.~\ref{fig:Fig_05})~\cite{ashby1993materials}. The nanoaerogels lie below the upper bounds for peak stiffness and strength (Fig.~\ref{fig:Fig_05}a–d), reflecting a deliberate design trade-off that prioritizes ultralow density together with thermomechanical resilience and integration compatibility over structural performance---an appropriate balance for materials that must withstand handling, packaging, and deployment in constrained geometries. In this context,  recoverability and stability under repeated deformation---captured by the mechanical-loss map (Fig.~\ref{fig:Fig_05}e)---are more informative than peak load-bearing capacity alone, showing that the nanoaerogels retain insulation-relevant compliance without entering a highly dissipative regime.

The thermal map (thermal conductivity versus density; Fig.~\ref{fig:Fig_05}f) highlights the central advantage of this platform: at comparable ultralow densities, the nanoaerogels occupy a lower room-temperature thermal-conductivity regime than most reported aerogels and other porous solids. When combined with the near-zero lateral coupling and near-zero thermal expansion quantified in Fig.~\ref{fig:Fig_04}c, this performance addresses a recurring reliability bottleneck in miniaturized architectures, where thermal cycling due to differential expansion and mechanical constraint can generate parasitic stresses, interfacial delamination, and damage to neighboring device features. Here, the nanoaerogel’s low Young’s modulus, high conformality, near-zero lateral coupling, and near-zero thermal expansion collectively mitigate stress build-up against device sidewalls. This synergy—coupling superinsulation with dimensional stability—is particularly advantageous for high-density microelectronics, thermoelectrics, and aerospace systems, where conventional insulation often leads to interfacial delamination and other reliability challenges.

In conclusion, our results establish the nanoaerogels presented here as a unified superinsulation platform that directly targets the integration bottleneck: a single material system that can be conformally introduced into nanoconfined voids while also deployed as a macroscale packaging layer, without sacrificing chemical robustness or thermomechanical stability. More broadly, the surfactant-templated hollow-tubular motif provides a design blueprint for hybrid porous solids in which transport properties and mechanical response can be co-optimized through controlled mesoscale topology. As power densities and environmental constraints continue to intensify, such co-design of nanoscale architecture and thermal packaging materials will be increasingly central to the performance and reliability of next-generation miniature systems.

\section*{Acknowledgments}
The authors are grateful to Professor Y.-C. Lee for his contributions to the research project in the area of thermal packaging. The authors also thank  V. Cherpak, B. Fleury, Q. Liu, J. McCracken, A. Nematollahisarvestani, and B. Senyuk for technical assistance in sample preparations and characterizations, as well as helpful discussions.~This research was partially supported by the Advanced Research Projects Agency$-$Energy (ARPA-E) under grant number DE-AR0001056.~The authors gratefully acknowledge the support and guidance provided by Dr. Joseph King, Dr. Laurent Pilon, and Dr. Ashok Gidwani throughout the course of the project.\\

\section*{Author Contributions}
M.I.H., and I.I.S. conceived the project and supervised the research. E.A. conducted experimental work. J.B.T.H. conducted the TEM analysis. P.R. prepared the Ashby material properties charts. E.A., P.R., K.A.B., M.I.H., and I.I.S analyzed the data. The paper was prepared by E.A., P.R., M.I.H. and I.I.S., with contributions, feedback, and editing from all other co-authors.

\bibliographystyle{ieeetr}
\bibliography{biblio}

\section*{Methods}
\textbf{Nanoaerogel precursor formulation.} Nanoaerogel precursors were prepared via a surfactant-templated sol–gel process involving the sequential addition of a surfactant, a silane precursor, and acid/base catalysts. The fabrication procedure entails the acid-catalyzed hydrolysis of a silsesquioxane precursor, followed by base-catalyzed polycondensation, gelation, thermal curing, solvent exchange, and supercritical drying. In a typical optimized formulation, cetyltrimethylammonium bromide (CTAB) was dissolved in deionized (DI) water, after which methyltrimethoxysilane (MTMS) and glacial acetic acid were added to initiate silane hydrolysis. Subsequently, N,N,N',N'-tetramethylethylenediamine (TMEDA) was introduced as a base catalyst to induce polycondensation and crosslinking of the hydrolyzed siloxane species, resulting in gel formation. The resulting hydrogels were thermally cured at $55\,^{\circ}\mathrm{C}$ for 72 h to stabilize the network architecture. After curing, the hydrogels were subjected to sequential alcohol washing to yield alcogels, which were subsequently dried under supercritical CO$_2$ conditions to produce the final nanoaerogel structure. Optimized precursor compositions for porosities ranging from 89\% to 95\% are provided in Extended Data Table 1.

\textbf{Fabrication and encapsulation of the nanostructured device.} The experimental platform consisted of a ultra thin suspended silicon membrane with an integrated array of nanowalls; such nanostructured systems are referred to as nanophononic metamaterials (NPMs) \cite{PhysRevLett.112.055505,hussein2020thermal}. The geometry of the NPM devices is illustrated in Fig. 1(e), where the base membrane and nanowalls are most evident in the image with length scale of 1 $\mu\mathrm{m}$). The base membrane thickness is on the order of 100-200 nm. The function of this particular device was to reduce the thermal conductivity in a manner that keeps the electrical properties intact, and thus enable elevated thermoelectric energy conversion performance~\cite{spann2023semiconductor}. The NPM device was fabricated on silicon-on-insulator die and encapsulated by sequential precursor infiltration.  A miniature version of the custom molds used for the full packaging demonstration was fabricated using glass cover slips and spacers that were removed after the nanoaerogel was fully cured.  The thermal conductivity of the same NPM devices was measured before and after encapsulation using procedures described below.   

The proposed package for a complete thermoelectric device is illustrated in Extended Data Fig. 1-3.  The packaging process in Extended Data Fig. 1 was tested using a dummy silicon chip, as documented in Extended Data Fig. 2.  A bonding layer was applied to the exposed surface of the chip, and copper nanoparticle epoxy was used as the bonding medium to ensure high-temperature compatibility. A machined copper component was subsequently attached to form a mechanically robust assembly, with perforations in the copper cap enabling infiltration of the nanoaerogel precursor into the internal cavities.  (Extended Data Fig. 1--2a--c). To enable infiltration into the narrow gap between the copper and glass components of the device test structures, a custom mold comprising glass substrates, flexible polymer films, and rubber spacers was fabricated (Extended Data Fig. 1--2d). The assembly was submerged in the precursor solution, where gelation produced a hydrogel that subsequently transitioned through alcogel and aerogel stages. Excess alcogel surrounding the assembly was gently removed to define the device geometry. Controlled drying yielded a conformal aerogel–matrix composite device (Extended Data Fig. 1--2e-f). The test assembly integrated with the nanoaerogel, together with the corresponding schematic, is shown in Extended Data Fig. 1--2g-h. Two aerogel-integrated assemblies were then bonded together to demonstrate the packaging architecture for the proposed dual-TED device architecture.  The corresponding heat-flow pathways for the proposed device are illustrated in Extended Data Fig. 3.

\textbf{Fabrication of nanoaerogel samples for characterization.} Additional pristine nanoaerogel samples were fabricated independently for thermal and mechanical characterization. Nanoaerogel films with thicknesses ranging from 2–6 mm were prepared using custom molds consisting of two glass substrates separated by a 300 $\mu$m Mylar spacer; silicone rubber spacers were used to define the final film thickness. After injection of the base-treated precursor, the molds were sealed with a two-component epoxy adhesive and allowed to undergo gelation and curing. The resulting hydrogel slabs were removed from the molds and subjected to solvent exchange to form alcogels. Test specimens with the required dimensions were then cut from these larger slabs for thermal conductivity measurements and tensile or bending tests. For compression testing, cylindrical samples with a diameter of 7 mm were prepared using glass cylinder molds. Following gelation, these hydrogels were removed, trimmed to the required dimensions, and processed via the same supercritical CO$_2$ drying procedure used for the integrated devices.

\textbf{Supercritical drying of device assemblies and alcogel samples.} Supercritical drying of the integrated device assemblies and pristine alcogel specimens was performed using a commercial critical point dryer (CPD; Tousimis AutoMegaSamdri) equipped with a chamber 6.5-inch in diameter and 1-inch in depth. Samples were placed in the chamber, which was prefilled with ethanol, then sealed and cooled to $5\,^{\circ}\mathrm{C}$. Liquid $\text{CO}_2$ was introduced into the chamber while the ethanol was gradually purged to ensure complete solvent exchange. After residual ethanol had been replaced by $\text{CO}_2$, the chamber temperature was raised above $40\,^{\circ}\mathrm{C}$ while maintaining the pressure above $\sim$1,500 psi to reach the supercritical state of $\text{CO}_2$. Under supercritical conditions, the pressure was reduced to $1\,\text{atm}$ at a controlled rate of $25\,\text{psi}\,\text{min}^{-1}$ to prevent structural collapse of the nanoporous network. Finally, the chamber was cooled, and the dried nanoaerogel samples and encapsulated device assemblies were retrieved.

\textbf{Transmission electron microscopy and tomography.} Nanoscale imaging of nanoaerogels across four distinct densities was performed using a TITAN KRIOS F4 Selectris transmission electron microscope. Image processing and statistical analysis were conducted using the FIJI package. For TEM imaging, nanoaerogel samples were sectioned into approximately $2 \times 2 \times 2\text{ mm}^3$ cubes, and small fragments were deposited onto 300-mesh carbon-coated copper grids. The polysiloxane network diameter was quantified at more than 20 randomly selected locations per micrograph (Fig.~\ref{fig:Fig_02}). To ensure representative statistics, two micrographs from different regions of the TEM grid were analyzed to determine the average network diameter from measured feature widths. TEM micrographs resolved the nanoscale architecture, revealing individual hollow nanotube-like features and an interconnected porous network.\\
\indent For TEM tomography, sample preparation involved a two-step process: deposition of gold nanoparticle fiducial markers followed by the placement of nanoaerogel fragments. First, $10\text{ }\mu\text{L}$ of CTAB-capped gold nanoparticle solution was deposited onto 300-mesh carbon-coated TEM grids. These nanoparticles were synthesized following the protocol reported by Chateau et al \cite{chateau2015gold} and used without further modification. After approximately 30 s, excess solution was removed, and the grids were air-dried. Nanoaerogel fragments (${\sim}2 \times 2 \times 2\text{ mm}^3$) were then generated between two clean razor blades and transferred onto the fiducial-coated grids via conformal contact. Grids were inspected using an optical microscope (Olympus BX-51) to identify suitable fragments for analysis. During tomography acquisition, the grid was positioned at the eucentric height to verify the unobstructed tilt range. Automated tilt series were collected using SerialEM, typically over tilt angles from $-65^{\circ}$ to $+65^{\circ}$ with $1^{\circ}$ increments. Images were acquired at a nominal magnification of 87,000× with a defocus of ${\sim}0.2\text{ }\mu\text{m}$ (Extended Data Fig. 4). Three-dimensional reconstructions were generated using the IMOD software package with a weighted back-projection algorithm, as previously described by Kremer et al \cite{kremer1996computer}.

\textbf{Cryo-electron microscopy sample preparation and imaging.} Cryo-transmission electron microscopy (cryo-TEM) was used to visualize the kinetic evolution of surfactant self-assembly that templates the polysiloxane nanotube network. Samples were prepared on Quantifoil R2/2 holey carbon grids (Electron Microscopy Sciences), which were rendered hydrophilic by plasma cleaning for $30\,\mathrm{s}$ at ${\sim}10^{-1}\,\mathrm{Torr}$ (${\sim}0.002\,\mathrm{psi}$) prior to use. A $4\,{\mu}\mathrm{L}$ aliquot of the sample was deposited onto the grid and subjected to single-sided blotting for $5\text{--}7\,\mathrm{s}$ at ${\sim}100\%$ relative humidity and $4\,^{\circ}\mathrm{C}$ using a Leica EM GP2 plunge freezer. The grids were rapidly vitrified by plunging into liquid ethane and maintained below $-160\,^{\circ}\mathrm{C}$ during liquid nitrogen storage and transfer to the microscope to prevent devitrification.\\
\indent Imaging was conducted under low-dose conditions using SerialEM to minimize radiation damage~\cite{ten2018manipulating}. Micrographs were acquired at the eucentric height using a defocus range of $-1$ to $-3\,{\mu}\mathrm{m}$. Cryo-electron tomography of the precursor mixture resolved numerous ${\sim}5\,\mathrm{nm}$ templating particles (Fig. ~\ref{fig:Fig_02}a). At an intermediate stage of gelation, induced by the addition of $5\,\mathrm{mM}$ base, micellar assemblies with an average diameter of $5.5 \pm 0.9\,\mathrm{nm}$ ($n = 30$) were observed (Fig. 2a, insets). Three-dimensional reconstructions of the tomograms (Fig. ~\ref{fig:Fig_02}b, inset) were generated using the IMOD software package with a weighted back-projection algorithm \cite{mastronarde2005automated}.

\textbf{Porosity and nanoscale morphology characterization.} Specific surface area and pore characteristics of the nanoaerogel samples were determined using the Brunauer–Emmett–Teller (BET) method. Nitrogen adsorption–desorption measurements were conducted at 77 K using a Quantachrome NOVA Touch pore analyzer. For each measurement, approximately 30–50 mg of nanoaerogel was placed in glass tube holders, dried, and outgassed at 100 °C for 24 h before analysis. Specific surface area was calculated using the multipoint BET method in ASiQwin software by fitting the linear region of the adsorption isotherm over the relative pressure range $P/P_0 = 0.03\text{--}0.30$. Total pore volume was estimated from the volume of nitrogen adsorbed at $P/P_0 \approx 0.99$.\\
\indent A BET plot was constructed as $(W(P_0/P - 1))^{-1}$ versus relative pressure, $P/P_0$. From the linear region, typically $P/P_0 = 0.05\text{--}0.30$, the slope $S$ and intercept $I$ were obtained to calculate the monolayer adsorption capacity $W_m$ as
\begin{equation}
    W_m = \frac{1}{S + I}.
\end{equation}
The total surface area $S_t$ was subsequently determined according to the following relation:
\begin{equation}
    S_t = \frac{N_A A_x W_m}{M},
\end{equation}
where $N_A$ is Avogadro’s number, $M$ is the molecular weight of the adsorbate, and $A_x$ is the cross-sectional area of the nitrogen molecule (16.2 Å$^2$). Pore size distributions were determined from the nitrogen adsorption–desorption isotherms measured over the relative pressure range $P/P_0 = 10^{-3}\text{--}1$ using non-local density functional theory (NLDFT) models implemented in the instrument software. Pore volume distributions are presented in Fig. 2g, and corresponding adsorption isotherms and BET data are summarized in Fig. 2h.

\textbf{Thermal characterization.} The thermal conductivity of the etched Si membranes shown in Fig.~\ref{fig:Fig_01}e was measured on a suspended-membrane test structure using laser heating combined with Raman thermometry. A 532~nm laser (Coherent Verdi) was focused at normal incidence onto a large central heating pad suspended by eight membranes connected to two room-temperature heat-sink pads. Raman spectra acquired using the same laser were used to quantify the temperature rise, \(\Delta T\), induced by absorbed optical power from the shift of the Si Raman peak, \(\Delta\nu\), via
\begin{equation}
T\left(^{\circ}\mathrm{C}\right)=23.2-50.4\left[\Delta\nu-1.1(\Delta\nu)^2\right],
\end{equation}
where \(\Delta\nu\) is in cm\(^{-1}\). The room-temperature peak position for each data set was obtained by collecting spectra at the edge of a heat-sink pad adjacent to the suspended region. This approach is conceptually similar to two-laser Raman thermometry \cite{Reparaz2014TwoLaserRaman}, with modifications to account for the present device geometry.

The laser was focused using a microscope objective to a spot diameter of approximately \(0.8~\mu\)m, defined at the 1/\(e^{2}\) intensity level. Neutral-density filters were used to vary the incident power. Measurements were performed in a small vacuum chamber evacuated to \(< 4\times10^{-4}\)~Pa (\(3\times10^{-6}\)~Torr). This vacuum environment suppressed parasitic heat losses across the gap between the absorber pad and the substrate and minimized heat exchange through air within the nanostructured region. Raman spectra were collected with a liquid-nitrogen-cooled CCD array detector.

The thermal conductivity \(\kappa\) was extracted from the measured temperature rise \(\Delta T\) using
\begin{equation}
\kappa=\left(\frac{P_m}{\Delta T}\right)\left(\frac{L}{A}\right),
\end{equation}
where \(P_m\) is the power transmitted through the supporting membranes, \(L\) is the membrane length between the heating pad and the heat sinks, and \(A\) is the total cross-sectional area of all membrane and wall assemblies. The value of \(P_m\) was obtained by measuring the beam power near the specimen position using a calibrated photodiode. This value was corrected for transmission losses through the remaining optics and for specimen reflectance, which was measured separately for each specimen. Typical absorbed powers ranged from 0.1 to 5~mW.\\
\indent When the structures were embedded in nanoaerogel, an additional correction was applied to account for conductive heat leakage from the heating pad to the substrate through the nanoaerogel. Although the nanoaerogel thermal conductivity is extremely low (\(\sim 12~\mu\)W\,m$^{-1}$\,K$^{-1}$), the heating-pad area is orders of magnitude larger than \(A\) and the pad-to-substrate gap is \(\sim 1~\mu\)m. Consequently, the power loss through the nanoaerogel was estimated to be \(\sim 50\%\) of the power absorbed by the pad. The effective cross-sectional area \(A\) was determined using finite-element simulations of diffusive heat flow through a solid body with an equivalent variable cross-section, constructed from electron microscopy images of the membrane and wall assemblies. The overall uncertainty in the extracted thermal conductivity is approximately 15\%.\\
\indent \textbf{Thermal stability analysis.} Thermogravimetric analysis of the $\Phi$-91 nanoaerogel was performed using a NETZSCH STA 449 F1 Jupiter thermogravimeter. The sample was placed in an alumina crucible and heated from $25$ to $500\,^{\circ}\mathrm{C}$ at a constant rate of $5\,^{\circ}\mathrm{C}\,\text{min}^{-1}$ under continuous argon flow. Relative mass loss and the derivative mass loss rate, $dm/dt$, or derivative thermogravimetry, were recorded as a function of temperature to define the material's thermal stability limits (Fig.~\ref{fig:Fig_03}c).\\
\indent \textbf{Thermomechanical characterization.} The tensile thermo-mechanical properties of the nanoaerogels were characterized using a DMA 850 instrument (TA Instruments) equipped with a standard tension clamp. Compression and three-point bending tests, together with cyclic loading–unloading experiments, were conducted using an RSA-G2 solids analyzer (TA Instruments). During these measurements, the applied force and displacement were recorded and converted into stress–strain data using the initial sample dimensions and TRIOS software (TA Instruments). Dynamic mechanical analysis was also performed under oscillatory loading across a range of frequencies to evaluate the storage modulus $E'$ and loss factor $\tan \delta$. The frequency-dependent mechanical response at elevated angular frequencies is reported in Fig.~\ref{fig:Fig_04}d and Extended Data Fig. 7d--f.

\end{document}


\title{Extended Data: \\ ``Nanoaerogels with extreme thermomechanical properties for miniaturized thermal packaging''}

\date{}
\maketitle

\begin{table*}[ht]
\centering
    \begin{tabular}{|l|l|l|l|l|ll|}
    \hline
    \multicolumn{1}{|c|}{\multirow{2}{*}{Porosity}} & \multicolumn{1}{c|}{\multirow{2}{*}{CTAB (g)}} & \multicolumn{1}{c|}{\multirow{2}{*}{H$_2$O (g)}} & \multicolumn{1}{c|}{\multirow{2}{*}{MTMS (g)}} & \multicolumn{1}{c|}{\multirow{2}{*}{Acetic Acid ($\mu$L)}} & \multicolumn{2}{c|}{Base solution} \\ \cline{6-7} 
    \multicolumn{1}{|c|}{} & \multicolumn{1}{c|}{} & \multicolumn{1}{c|}{} & \multicolumn{1}{c|}{} & \multicolumn{1}{c|}{} & \multicolumn{1}{c|}{H$_2$O (g)} & \multicolumn{1}{c|}{TMEDA ($\mu$L)} \\ \hline
    $\Phi$-89 & 2 & 50 & 30 & 3.3 & \multicolumn{1}{l|}{15} & 126 \\ \hline
    $\Phi$-91 & 2 & 52 & 25 & 3.2 & \multicolumn{1}{l|}{16} & 124 \\ \hline
    $\Phi$-93 & 2 & 58 & 20 & 3.1 & \multicolumn{1}{l|}{17} & 122 \\ \hline
    $\Phi$-95 & 2 & 60 & 17 & 3.0 & \multicolumn{1}{l|}{18} & 120 \\ \hline
    \end{tabular}
    \caption{\textbf{Extended Data Table 1|Precursor compositions and processing parameters for fabricating nanoaerogels.}
    Optimized precursor formulations and processing conditions used to synthesize surfactant-templated silsesquioxane nanoaerogels with targeted porosities \(\Phi\). Listed quantities include the masses, volumes or molar amounts, as appropriate, of CTAB, deionized water, MTMS, acetic acid, and base catalyst (TMEDA), together with curing/aging conditions and drying route (supercritical CO$_2$ unless noted). The formulations yield monolithic samples spanning the porosity range from \(\Phi=89\)–95 (corresponding densities provided in the table) and were used throughout the manuscript unless otherwise specified.}
    \label{tab:ExtendedTable1}
\end{table*}

\begin{figure*}[h]
  \includegraphics[width=\textwidth]{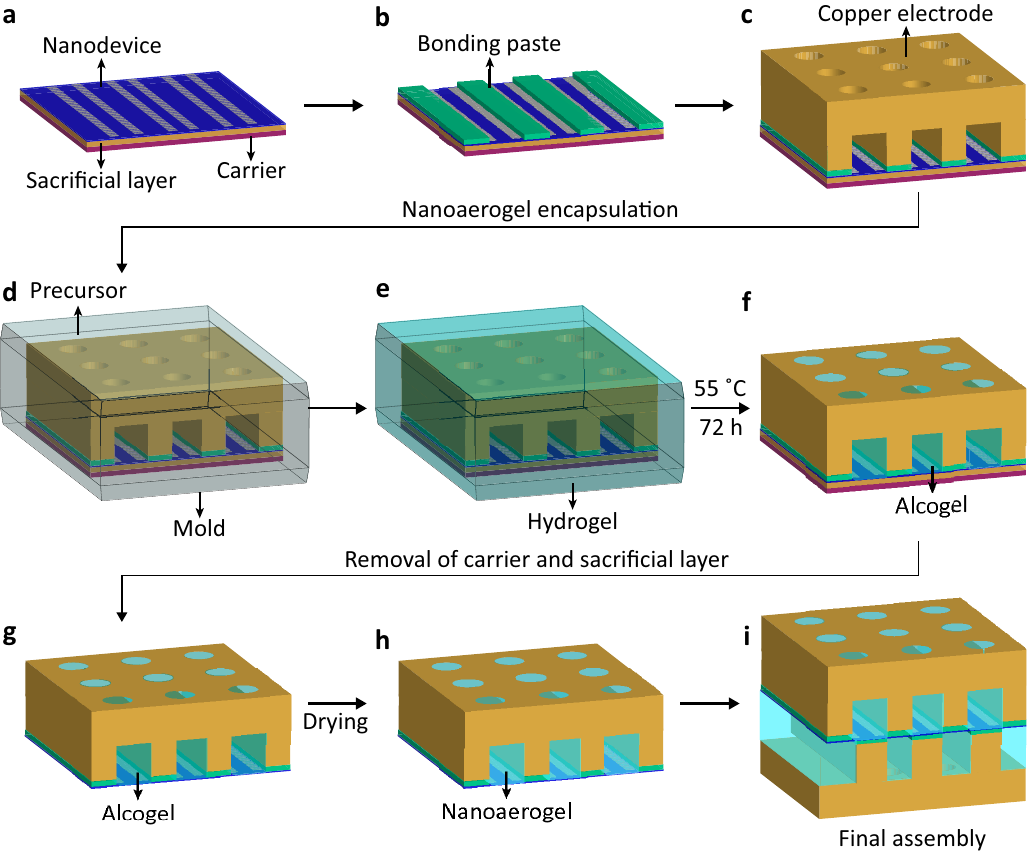}
  \centering
  \caption{\textbf{Extended Data Fig. 1|Proposed process flow for nanoaerogel encapsulation of an architected device assembly.}
\textbf{a--c,} Device assembly before encapsulation. \textbf{a,} Schematic of the nanodevice (blue) supported on a sacrificial layer (yellow) on a carrier wafer. \textbf{b,} Application of a bonding paste to the device surface (green; copper-nanoparticle epoxy for high-temperature use or silver epoxy for lower-temperature use). \textbf{c,} Bonding of the copper electrode block to form the stack. A bare silicon chip was used in place of a nanodevice in the packaging demonstration.
\textbf{d--f,} Nanoaerogel casting, gelation, and solvent exchange. \textbf{d,} The assembled stack is placed in a mold and submerged in the nanoaerogel precursor solution to enable infiltration and encapsulation. \textbf{e,} Gelation and curing of the precursor to form a hydrogel at 55\,\(^{\circ}\)C for 72\,h. \textbf{f,} Solvent exchange converts the hydrogel to an alcogel (isopropyl alcohol), preparing the structure for drying.
\textbf{g--i,} Release, drying, and final packaging. \textbf{g,} Removal of the carrier wafer and sacrificial layer (by thermal release, solvent processing, or laser-assisted release, depending on the assembly) to expose the encapsulated device. \textbf{h,} Drying of the alcogel to form the nanoaerogel. \textbf{i,} Two encapsulated halves are bonded to form the final packaged device assembly.}

\end{figure*}

\begin{figure*}[ht]
  \includegraphics[width=\textwidth]{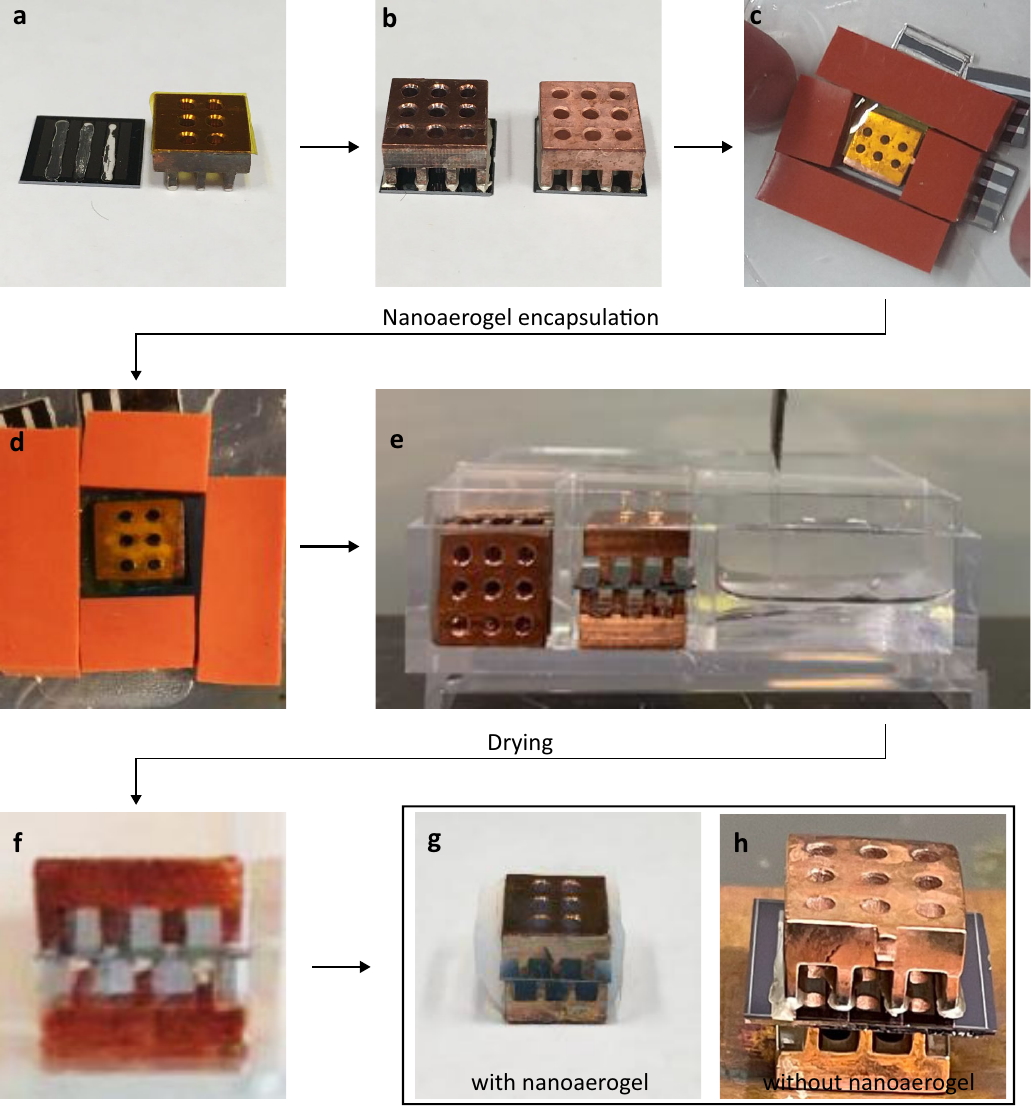}
  \centering
    \caption{\textbf{Extended Data Fig. 2|Photograph sequence of nanoaerogel encapsulation and drying demonstration for device assembly.}
    \textbf{a,} Silicon chip with bonding metal strips (substituting for a processed nanodevice), and copper electrode components before assembly. 
    \textbf{b,} Assembled stack after bonding the nanodevice to the copper electrode block. 
    \textbf{c,} Assembled stack positioned in a mold and immersed in the nanoaerogel precursor solution for encapsulation and infiltration. 
    \textbf{d,} Gelled hydrogel after curing at \(55\,^{\circ}\mathrm{C}\) for 72\,h, showing the device stack embedded within the gel.
    \textbf{e,} Solvent-exchange step, in which the hydrogel is washed in alcohol to form an alcogel prior to drying. 
    \textbf{f,} Alcogel-embedded assembly immediately before critical-point (supercritical) drying. 
    \textbf{g,} Completed assembly after critical-point drying, yielding a monolithic nanoaerogel encapsulant around the device.
    \textbf{h,} An assembly shown without nanoaerogel for comparison.}
\end{figure*}

\begin{figure*}[htb]
  \includegraphics[width=\textwidth]{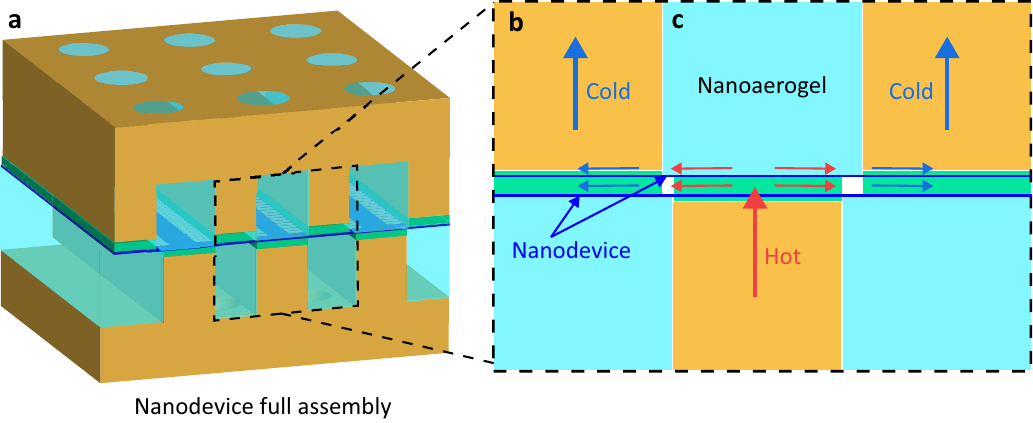}
  \centering
  \caption{\textbf{Extended Data Fig. 3|Schematic heat-flow pathway for proposed device.}
    \textbf{a,} Schematic of the completed assembly formed by bonding two encapsulated nanodevice halves, as shown in Extended Data Fig.~1i, with the nanoaerogel occupying the internal cavities between the copper electrode blocks. 
    \textbf{b,} Cross-sectional schematic highlighting the copper electrode regions and the embedded nanodevice layer, together with the imposed hot-side and cold-side boundary conditions. 
    \textbf{c,} Schematic of the nanoaerogel-filled region surrounding the nanodevice, indicating the dominant heat-flow path through the nanodevice while the nanoaerogel suppresses parasitic heat leakage through the surrounding volume.}
\end{figure*}

\clearpage

\begin{figure*}[htb]
  \includegraphics[width=\textwidth]{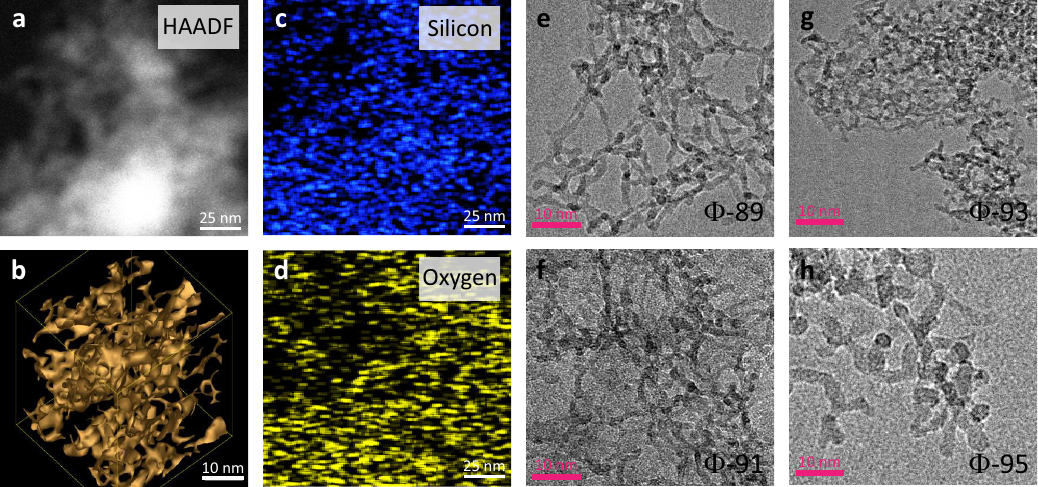}
  \centering
   \caption{\textbf{Extended Data Fig. 4|Elemental mapping and nanoscale pore architecture across porosity.}
\textbf{a,} High-angle annular dark-field scanning transmission electron microscopy (HAADF-STEM) image of a representative nanoaerogel with \(\Phi-95\).
\textbf{b,} Three-dimensional reconstruction/isosurface rendering visualizing the interconnected nanoscale framework for \(\Phi-95\).
\textbf{c,d,} Cryo-EELS elemental maps acquired from the same region as \textbf{a}, showing the spatial distribution of Si (\textbf{c}) and O (\textbf{d}) within the nanoaerogel network for \(\Phi-95\).
\textbf{e--h,} Transmission electron microscopy (TEM) images showing the nanoscale pore architecture for nanoaerogels with \(\Phi-89\) (\textbf{e}), \(\Phi-91\) (\textbf{f}), \(\Phi-93\) (\textbf{g}) and \(\Phi-95\) (\textbf{h}).}
\end{figure*}

\begin{figure*}[htb]
  \includegraphics[width=\textwidth]{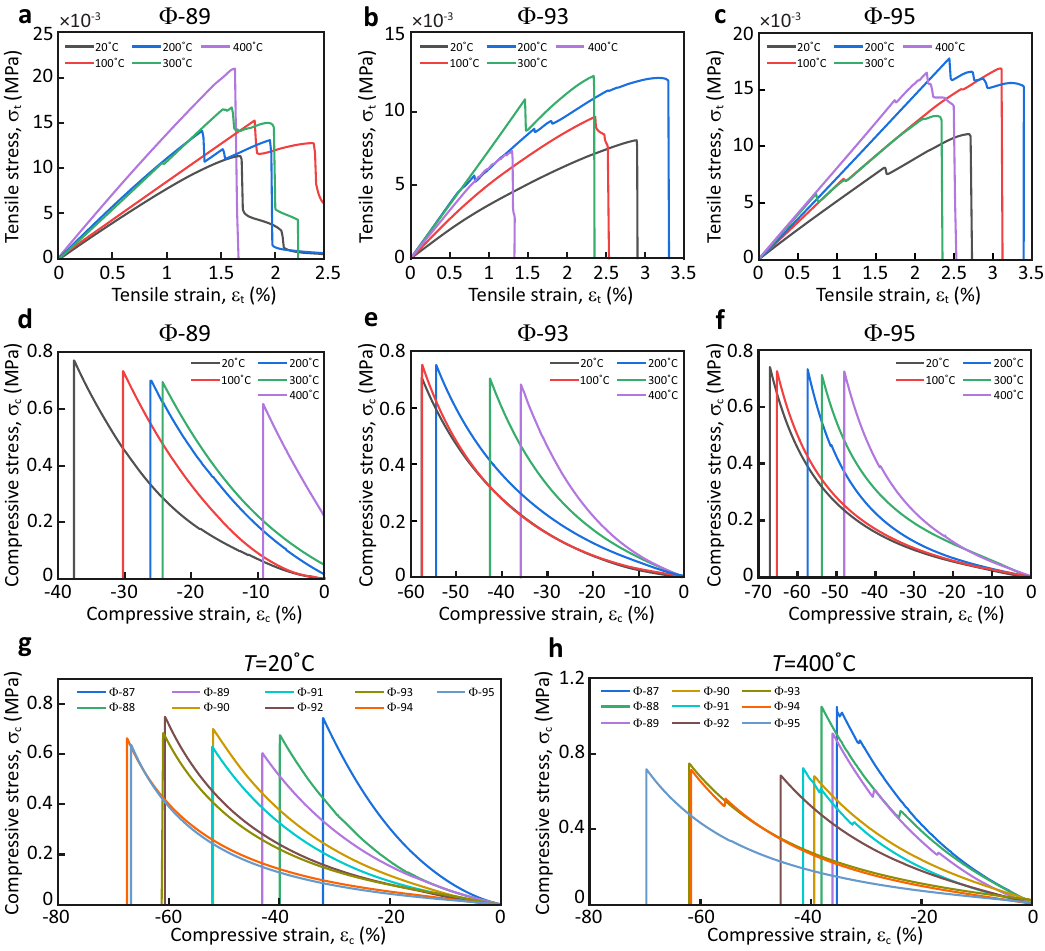}
  \centering
  \caption{\textbf{Extended Data Fig. 5|Thermoelastic stress--strain response across porosities.}
\textbf{a--c,} Uniaxial tensile stress--strain curves for nanoaerogels with \(\Phi-89\) (\textbf{a}), \(\Phi-93\) (\textbf{b}), and \(\Phi-95\) (\textbf{c}), measured from \(20\) to \(400\,^{\circ}\mathrm{C}\).
\textbf{d--f,} Uniaxial compressive stress--strain curves for \(\Phi-89\) (\textbf{d}), \(\Phi-93\) (\textbf{e}), and \(\Phi-95\) (\textbf{f}) over the same temperature range.
\textbf{g,h,} Compressive stress--strain curves for the porosity series, \(\Phi-87\)–95, at \(20\,^{\circ}\mathrm{C}\) (\textbf{g}) and \(400\,^{\circ}\mathrm{C}\) (\textbf{h}), highlighting systematic temperature-dependent stiffening across compositions.}
\end{figure*}

\begin{figure*}[htb]
  \includegraphics[width=\textwidth]{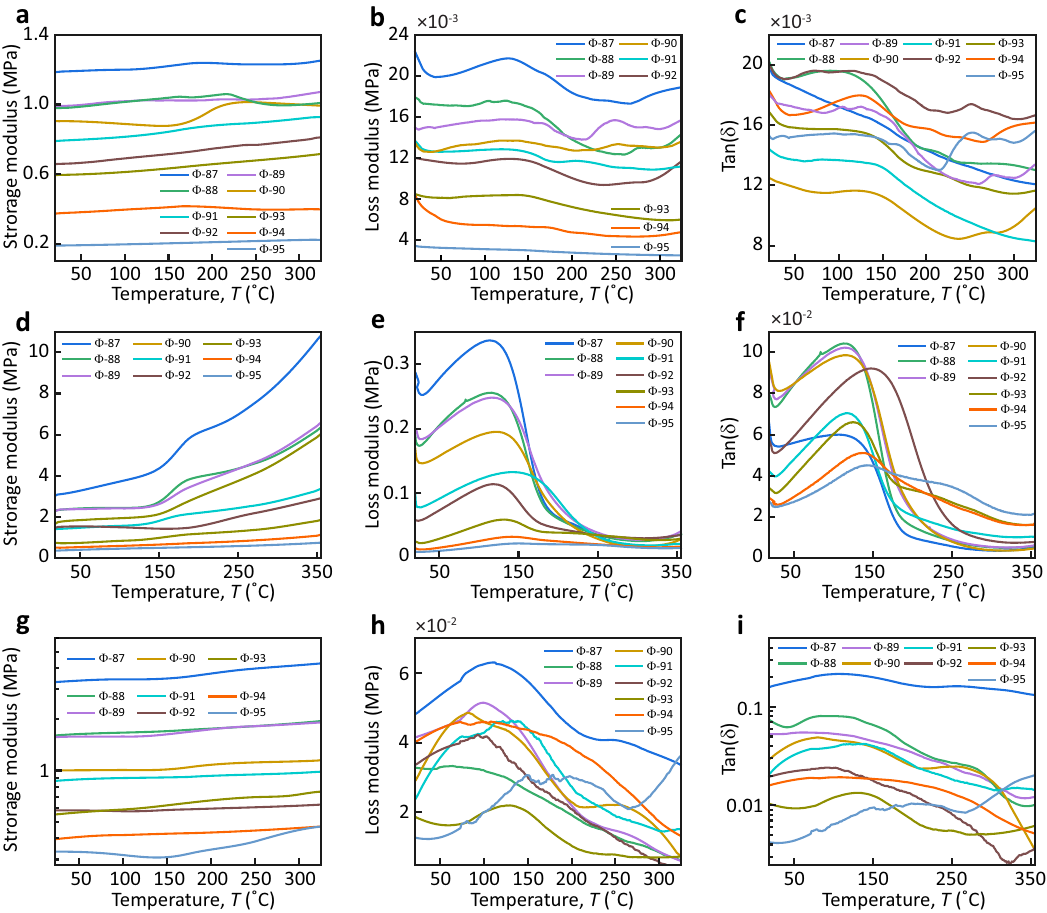}
  \centering
  \caption{\textbf{Extended Data Fig. 6|Temperature-dependent viscoelastic response across loading modes.}
Dynamic mechanical analysis (DMA) of nanoaerogels spanning \(\Phi-87\)–95 as a function of temperature.
\textbf{a--c,} Oscillatory tensile measurements showing storage modulus (\textbf{a}), loss modulus (\textbf{b}), and \(\tan\delta\) (\textbf{c}).
\textbf{d--f,} Oscillatory compression measurements showing storage modulus (\textbf{d}), loss modulus (\textbf{e}), and \(\tan\delta\) (\textbf{f}).
\textbf{g--i,} Oscillatory three-point bending measurements showing storage modulus (\textbf{g}), loss modulus (\textbf{h}), and \(\tan\delta\) (\textbf{i}) for the same porosity series.}
\end{figure*}

\begin{figure*}[htb]
  \includegraphics[width=\textwidth]{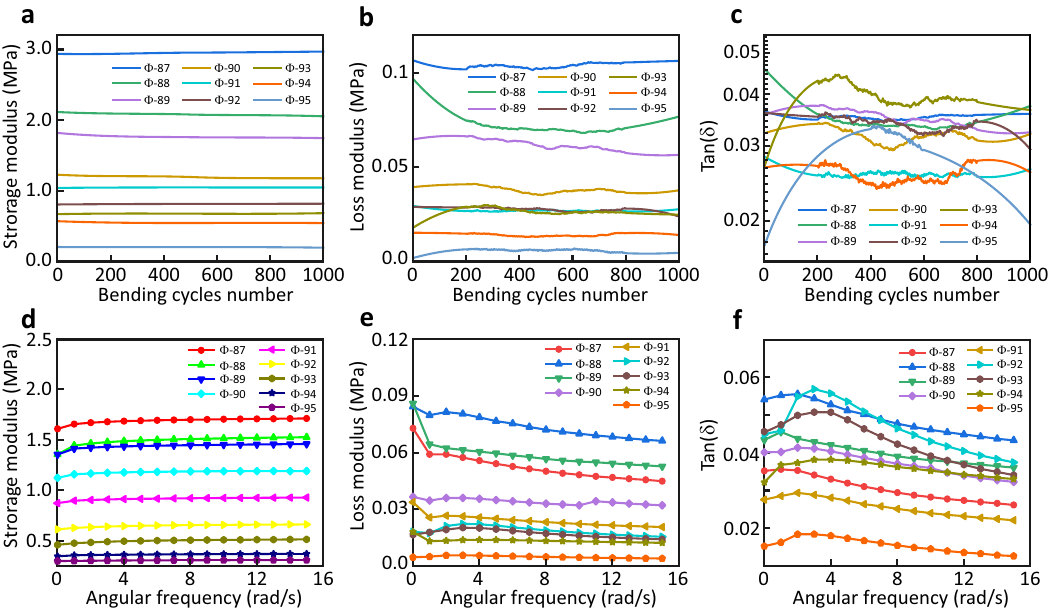}
  \centering
  \caption{\textbf{Extended Data Fig. 7|Stability and frequency-dependent viscoelastic response.}
\textbf{a--c,} Three-point bending oscillatory measurements over 1000 cycles for nanoaerogels with \(\Phi-87\)–95, showing storage modulus (\textbf{a}), loss modulus (\textbf{b}), and \(\tan\delta\) (\textbf{c}), and demonstrating a stable viscoelastic response under repeated loading.
\textbf{d--f,} Frequency sweep vibration measurements for the same porosity series, showing storage modulus (\textbf{d}), loss modulus (\textbf{e}), and \(\tan\delta\) (\textbf{f}) as functions of angular frequency.}
\end{figure*}